\documentclass[conference]{IEEEtran}
\IEEEoverridecommandlockouts

\usepackage{cite}
\usepackage{amsmath,amssymb}
\usepackage[braket, qm]{qcircuit}
\usepackage{graphicx}
\usepackage{textcomp}
\usepackage{array}
\usepackage{fancyhdr}
\usepackage{hyperref}
\newcommand{\vpad}{\rule{0pt}{2.5ex}\rule[-1ex]{0pt}{0pt}}
\newcolumntype{L}{>{\vpad}l}
\newcolumntype{C}{>{\vpad}c}

\DeclareGraphicsExtensions{.png,.pdf,.jpg,.jpeg}
\graphicspath{{figures/}}

\def\BibTeX{{\rm B\kern-.05em{\sc i\kern-.025em b}\kern-.08em
    T\kern-.1667em\lower.7ex\hbox{E}\kern-.125emX}}

\fancypagestyle{publication}{
	\fancyhf{}
	\fancyhead[C]{\footnotesize
		Published in 2026 International Conference on Quantum Communications, Networking, and Computing (QCNC)
		\hyperlink{ieeecopyright}{\textsuperscript{*}}
	}

}

\begin{document}

\title{Towards Real-World Solutions: QSVM with NSGA-II Feature Map Search for Imbalanced Classification}

\author{\IEEEauthorblockN{Jay Patel}
\IEEEauthorblockA{\textit{CIBC} \\
\textit{University of Toronto}\\
Toronto, Canada \\
jaym.patel@mail.utoronto.ca}
\and
\IEEEauthorblockN{Yaqi Han}
\IEEEauthorblockA{\textit{CIBC} \\
Toronto, Canada \\
yaqi.han@cibc.com}
\and
\IEEEauthorblockN{Erin Li}
\IEEEauthorblockA{\textit{CIBC} \\
Toronto, Canada \\
erin.li@cibc.com}
\and
\IEEEauthorblockN{Jamal Kawach}
\IEEEauthorblockA{\textit{CIBC} \\
Toronto, Canada \\
jamal.kawach@cibc.com}

}

\maketitle
\thispagestyle{publication}

\begingroup
\renewcommand{\thefootnote}{\fnsymbol{footnote}}
\footnotetext[1]{%
	\hypertarget{ieeecopyright}{}%
	\copyright~2026 IEEE. Personal use of this material is permitted.  Permission from IEEE must be obtained for all other uses, in any current or future media, including reprinting/republishing this material for advertising or promotional purposes, creating new collective works, for resale or redistribution to servers or lists, or reuse of any copyrighted component of this work in other works.

	\par\medskip
	Published version:
	\url{https://doi.org/10.1109/QCNC69040.2026.00053}
}
\endgroup

\begin{abstract}
We assess whether quantum models can be a practical choice for imbalanced datasets where good minority class performance is required. The proposed pipeline uses a multi-objective genetic search (NSGA-II) to discover compact feature maps under fixed qubit and depth budgets and pre-computes Gram matrices on GPU for efficiency. We compare against classical baselines on a financial dataset and measure the effect of decision-threshold selection on F1. Using QSVM as a base model of the pipeline, we obtain an F1 within about one hundredth of strong classical baselines at the default threshold and observe a stable precision--recall trade-off across a broad range of thresholds. Taken together, these results suggest that compact feature-map search and efficient circuit evaluation are key ingredients for deploying competitive quantum models for minority-class classification at this data scale.
\end{abstract}


\section{Introduction}
Classification is a foundational task in machine learning across domains such as finance, healthcare, and cybersecurity. Despite significant progress and the development of mature algorithms, classification remains challenging in some cases, especially with limited minority class representation and complex feature spaces. It is important to address this for cases such as rare event detection, where the minority class carries more value and occurs rarely.   

Recently, quantum machine learning (QML)\cite{Schuld:2014wal,Biamonte:2016ugo} has emerged as a promising approach for advancing machine learning tasks. Leveraging the principles of quantum computing, QML algorithms offer theoretical advantages in computational speed and expressive feature mapping, which may be particularly beneficial for complex and imbalanced data distributions. Researchers have explored a range of QML models for classification — including quantum neural networks (QNN)\cite{Innan:2024dgx,Landman:2022men}, variational quantum classifiers (VQC)\cite{Yano:2020wkz,Thumwanit:2021yjg,Shen:2024zpe}, and quantum support vector machines (QSVM)\cite{9915517,Suzuki:2023dxw,Haug:2021kom,Krunic:2021wiv,Peters:2021fap,Vasques:2023pww}. Some works study the comparison between models\cite{Innan:2023myj,Alami:2024twn} or combining them for ensemble learning\cite{Ray:2022rpn}.

Among QML models, the quantum support vector machine stands out for its robust theoretical foundation and practical relevance to classification. QSVM leverages quantum kernels to map data into high-dimensional Hilbert spaces, potentially enhancing separability for imbalanced datasets. QSVM is built as a quantum-classical hybrid model, where the kernel function in a classical SVM is replaced with a quantum one. Previous QSVM studies often work with curated datasets with balanced class ratios and limited sample sizes ranging from a few hundred to a few thousand. To make it useful for practical application, it needs to be demonstrated that QSVM can work well with larger datasets and more imbalanced class ratios.

This work aims to address these gaps by investigating enhanced QSVM strategies for highly imbalanced classification. The key challenges of using QSVM for the classification of highly imbalanced datasets are the design of effective quantum kernels and encoding schemes tailored for the data. We utilize a genetic algorithm to find the best combination of gates and features for the quantum kernel to incorporate more features and improve minority class detection\cite{Altares-Lopez:2021zag}. We use a parallelized state-vector simulation for the execution of the quantum circuit. We base our study on a financial dataset and use the training subset of size $21000:600$ (negative:positive) with 30 features. The training data is undersampled and oversampled to have a class ratio of $35:1$, while the validation and test data has a class ratio of $\sim 579:1$. We compare our results to strong classical models. Our contributions emphasize an imbalance-aware feature-map search and a GPU-accelerated evaluation pipeline for quantum models at realistic data scales, using QSVM for assessing minority-class performance.
\section{Methodology}
\subsection{Overview}
\begin{figure*}[!t]
\centering
\includegraphics[width=\linewidth,height=0.38\textheight,keepaspectratio]{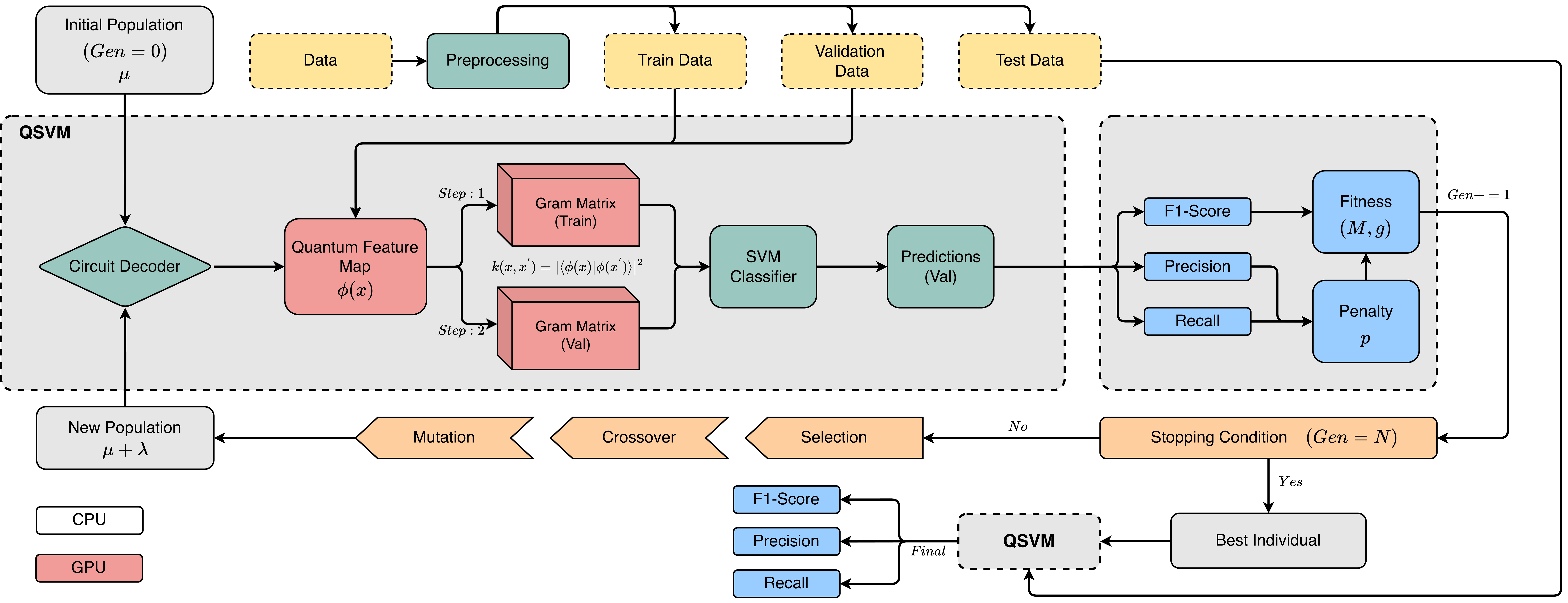}
\caption{Model Architecture}
\label{fig:arch}
\end{figure*}

We build an end-to-end pipeline that searches compact quantum feature maps (NSGA-II) and evaluates quantum models efficiently via GPU-accelerated state simulation and Gram matrix construction. GPU-based general matrix multiplications (GEMMs) are used to accelerate state preparation and Gram matrix construction. A genetic algorithm searches circuit structures under fixed qubit and depth budgets with an imbalance-aware fitness. We prioritize minority-class metrics, i.e. precision, recall, F1-score. Fig.~\ref{fig:arch} showcases the complete pipeline architecture of our model and in the sections ahead, we breakdown the pipeline in detail.

\subsection{Quantum Support Vector Machine}
Quantum Support Vector Machines (QSVMs) embed data into a quantum-defined feature space and apply a classical support vector machine over the resulting kernel~\cite{rebentrost2014quantum}. As in the kernel trick, one specifies a similarity function $k(x,x')$ corresponding to inner products in an implicit (potentially high-dimensional) feature space, and trains a margin-maximizing classifier on the associated Gram matrix. In the quantum setting, a data-embedded circuit prepares a state $\lvert \phi(x) \rangle$ from input $x$, and the kernel is defined as the squared magnitude of the inner product between two such states,
\begin{equation}
k(x,x') = \left|\left\langle \phi(x) \,\middle|\, \phi(x') \right\rangle\right|^2,
\end{equation}
which induces a quantum-enhanced feature space designed to provide expressive, task-specific geometries while retaining the optimization properties of classical SVMs.

Operationally, QSVM training mirrors the standard kernel SVM paradigm. Given labeled data $\{(x_i,y_i)\}$, the quantum kernel $k(\cdot,\cdot)$ is supplied via the chosen feature map, and the SVM solves a convex optimization to determine coefficients $\{\alpha_i\}$ and an offset $b$ that define the decision function
\begin{equation}
f(x) = \sum_{i} \alpha_i\, y_i\, k(x_i,x) + b.
\end{equation}
The classifier may consume either an explicitly assembled Gram matrix or evaluate the kernel function on demand. 

Several quantum feature-map designs are used, but each has limits on current hardware. ZFeatureMap and ZZFeatureMap usually map one input feature to one qubit, so the qubit count grows quickly as the number of features increases~\cite{Suzuki:2023dxw,Peters:2021fap}. Adding entangling layers and using repeated embedding of features increases circuit depth and gate count; on today’s noisy devices this raises error rates and lowers state fidelity, which can reduce kernel quality and limit usable data size~\cite{Peters:2021fap,Suzuki:2023dxw}. Hardware-efficient and problem-driven encodings can save resources but may lose expressivity; automated feature-map search aims to find compact circuits that balance these factors under strict budgets~\cite{Altares-Lopez:2021zag}. These limits make the choice of feature map and its tuning critical for QSVM performance.

\subsection{Genetic Algorithm for Feature-Map Generation}
We employ a multi-objective genetic algorithm (NSGA-II) to search over quantum feature maps that define the QSVM kernel~\cite{deb2002nsga2}. Each candidate feature map is a fixed-depth circuit on a fixed number of qubits (user-configurable). Individuals are encoded as fixed-length bitstrings partitioned into gate slots; each slot specifies a gate type from $\{\mathrm{Identity}, H, R_x, R_y, R_z, \mathrm{CNOT}\}$ and, for parameterized rotations, an angle index from a discrete grid (eight points uniformly spaced on $[0,\pi]$). For $R_x/R_y/R_z$, the executed rotation is the selected grid angle scaled by a feature value normalized to $[-1,1]$, producing an effective range of $[-\pi,\pi]$ and enabling data-dependent embedding across layers without unbounded parameters.

The evolutionary search is implemented using the DEAP library, which provides declarative primitives for multi-objective evolutionary algorithms~\cite{fortin2012deap}. We define the fitness tuple (maximize/minimize) and individual class via \texttt{creator}, and register operators in a \texttt{Toolbox}: two-point crossover (\texttt{tools.cxTwoPoint}), bit-flip mutation with independent bit probability (\texttt{tools.mutFlipBit}), and NSGA-II selection (\texttt{tools.selNSGA2}) for elitist non-dominated sorting with crowding distance. A $(\mu+\lambda)$ replacement scheme maintains elitism by selecting the next population from the union of parents ($\mu$) and offsprings ($\lambda$). To scale evaluations, we use DEAP's \texttt{toolbox.map} to parallelize fitness computation across individuals with Multiprocess~\cite{multiprocess}, while offloading kernel assembly to GPU. Random seeds for Python/NumPy and DEAP are fixed for reproducibility. Our search space and objectives are modified on top of prior work on automatic feature-map design~\cite{Altares-Lopez:2021zag}.

\subsubsection{Fitness Function}
The genetic search optimizes two objectives: (i) the validation-set F1-score, $M=\mathrm{F1}$ (to maximize), and (ii) a gate-based complexity score $g$ (to minimize) that couples parsimony to performance. Let $G$ denote the number of gates present in the circuit and $n_q$ the number of qubits; we define
\begin{equation}
g \;=\; \frac{G}{n_q} \;+\; \frac{G}{n_q}\,M^2 \;=\; \frac{G}{n_q}\,\bigl(1+M^2\bigr).
\end{equation}
NSGA-II is applied to the bi-objective vector $(\text{maximize } M,\;\text{minimize } g)$~\cite{deb2002nsga2}. A penalty term $p\le 0$ (defined below) is applied directly to the objectives in accordance with their optimize directions:
\begin{equation}
M^\star \;=\; M + p, 
\qquad
g^\star \;=\; g - p.
\end{equation}
Thus, a negative $p$ decreases the effective merit $M^\star$ and increases the effective complexity $g^\star$, jointly discouraging imbalanced or degenerate solutions. NSGA-II operates on the bi-objective vector $(\text{maximize } M^\star,\;\text{minimize } g^\star)$.

\subsubsection{Penalty Function (Precision–Recall Balance)}
Let $P$ denote precision and $R$ denote recall. With thresholds $\tau_1>\tau_2>\tau_3$ and penalty levels $\delta_1<\delta_2<\delta_3$ (all $\delta_k>0$), define
\begin{equation}
p_{\mathrm{prec}}=
\begin{cases}
0, & P>\tau_1,\\
-\delta_1, & \tau_2<P\le \tau_1,\\
-\delta_2, & \tau_3<P\le \tau_2,\\
-\delta_3, & P\le \tau_3,
\end{cases}
\end{equation}
and,
\begin{equation}
p_{\mathrm{rec}}=
\begin{cases}
0, & R>\tau_1,\\
-\delta_1, & \tau_2<R\le \tau_1,\\
-\delta_2, & \tau_3<R\le \tau_2,\\
-\delta_3, & R\le \tau_3.
\end{cases}
\end{equation}
The total penalty is $p=p_{\mathrm{prec}}+p_{\mathrm{rec}}\le 0$, which is applied to form $M^\star$ and $g^\star$ as above. Thresholds and levels are selected on preliminary validation to reflect the desired precision–recall balance under class imbalance.

\subsection{Gram (Kernel) Matrix Construction}
For an $n$-qubit feature map $U(x)$, each input $x$ is embedded as
\begin{equation}
\lvert\phi(x)\rangle \;=\; U(x)\,\lvert 0\cdots 0\rangle.
\end{equation}
Collect training, validation, and test state vectors row-wise as $\Psi_{\mathrm{train}}$, $\Psi_{\mathrm{val}}$, and $\Psi_{\mathrm{test}}$, and denote real and imaginary parts by superscripts $(\mathrm{Re})$ and $(\mathrm{Im})$. The Gram matrices are computed as single real-valued expressions, with elementwise squaring:
\begin{equation}
K_{\mathrm{train}} \;=\; \Bigl(\,\Psi_{\mathrm{train}}^{(\mathrm{Re})}\,\Psi_{\mathrm{train}}^{(\mathrm{Re})^{\top}} \;+\; \Psi_{\mathrm{train}}^{(\mathrm{Im})}\,\Psi_{\mathrm{train}}^{(\mathrm{Im})^{\top}}\,\Bigr)^{2},
\end{equation}
\begin{equation}
K_{\mathrm{val}} \;=\; \Bigl(\,\Psi_{\mathrm{val}}^{(\mathrm{Re})}\,\Psi_{\mathrm{train}}^{(\mathrm{Re})^{\top}} \;+\; \Psi_{\mathrm{val}}^{(\mathrm{Im})}\,\Psi_{\mathrm{train}}^{(\mathrm{Im})^{\top}}\,\Bigr)^{2},
\end{equation}
\begin{equation}
K_{\mathrm{test}} \;=\; \Bigl(\,\Psi_{\mathrm{test}}^{(\mathrm{Re})}\,\Psi_{\mathrm{train}}^{(\mathrm{Re})^{\top}} \;+\; \Psi_{\mathrm{test}}^{(\mathrm{Im})}\,\Psi_{\mathrm{train}}^{(\mathrm{Im})^{\top}}\,\Bigr)^{2}.
\end{equation}
We compute these matrices on GPU~\cite{okuta2017cupy} and pass the pre-computed $K$ directly to the SVM~\cite{pedregosa2011jmlr}. 

\subsubsection{Time–Memory Trade-off}
Let $d=2^n$, $L$ be the number of gates and $N$ be the number of training samples.
\begin{itemize}
\item State preparation: $O(N\,L\,d)$ time; $O(N\,d)$ memory if $\Psi_{\mathrm{train}}$ is materialized.
\item Kernel construction: $O(N^2\,d)$ time via dense real GEMMs; storing $K_{\mathrm{train}}$ requires $O(N^2)$ memory.
\item Throughput vs. memory: keeping $\Psi$ on device enables large GEMMs and faster threshold analyses but raises peak memory.
\item Precomputation benefits: amortizes kernel evaluation and avoids per-sample kernel calls inside the SVM~\cite{pedregosa2011jmlr}.
\end{itemize}

\section{Experiment Setup}

\subsection{Dataset}
We use the European credit card fraud dataset (ULB Machine Learning Group)~\cite{ULB_CreditCardFraud}. The full dataset contains 284{,}807 samples in class~0 and 492 samples in class~1. Each record has 30 features: two raw features (\textit{Time} and \textit{Amount}) and 28 anonymized components (\textit{V1}–\textit{V28}) obtained by PCA~\cite{ULB_CreditCardFraud}. This reflects extreme imbalance typical of minority-class problems.

\subsection{Data Partitioning and Resampling}
We use stratified sampling to create train/validation/test splits of 70\%/15\%/15\%. Within the training split (70\%), we control kernel size and GPU memory while maintaining imbalance by undersampling class~0 to 21{,}000 instances (NearMiss strategy) and oversampling class~1 to 600 instances using SMOTE~\cite{chawla2002smote}. Resampling pipelines follow imbalanced-learn best practices~\cite{lemaitre2017jmlr}. Validation and test subsets are left unchanged and preserve the original label distribution. All random seeds are fixed for reproducibility~\cite{lemaitre2017jmlr}.

\subsection{Models and Baselines}
Classical baselines include logistic regression (L2-regularized) and SVMs with linear/polynomial/RBF/sigmoid kernels, implemented with scikit-learn~\cite{pedregosa2011jmlr}, plus XGBoost~\cite{chen2016xgboost}. Details of the QSVM (our primary model) appear in the dedicated QSVM section.

\subsection{Preprocessing Pipelines}
All preprocessing is fit on the training subset only and applied to validation and test to avoid leakage.
\begin{itemize}
\item XGBoost: raw features (no scaling/transform)~\cite{chen2016xgboost}.
\item Logistic Regression and classical SVMs: $log$ transformation on skewed variables followed by robust scaling; for SVMs, additionally apply a bounded squashing (e.g., sigmoid with linear rescaling) to map features to $[-1,1]$~\cite{pedregosa2011jmlr}.
\item QSVM: $log$ transformation and robust scaling as above, plus squashing to $[-1,1]$ to keep data-dependent rotation angles within $[-\pi,\pi]$ in the feature map~\cite{Suzuki:2023dxw}.
\end{itemize}

\subsection{Hyperparameter Tuning}
Across all models, hyperparameters were tuned using Optuna~\cite{optuna}, optimizing validation-set F1 as the objective. Final configurations were selected based on the best F1 on the validation split and evaluated once on the held-out test set.
\begin{itemize}
\item SVMs/QSVM: tune $C$ (and $\gamma$ where applicable) on logarithmic grids with class weighting enabled; selection by F1~\cite{pedregosa2011jmlr}.
\item XGBoost: randomized search over learning rate, maximum depth, minimum child weight, $\gamma$, subsampling, and column sampling, with early stopping when applicable~\cite{chen2016xgboost}.
\item Genetic search (NSGA-II): fixed qubit/depth budget, two-point crossover, bit-flip mutation, and non-dominated sorting with crowding distance; population size and generation count are held constant across runs~\cite{deb2002nsga2,fortin2012deap,Altares-Lopez:2021zag}.
\end{itemize}

\subsection{Hardware and Software}
Quantum kernel simulation and Gram-matrix pre-computation are GPU-accelerated on an NVIDIA A100 (80\,GB GPU memory) with a host system providing 220\,GB RAM. Large real/complex GEMMs for constructing $K$ are executed with CuPy~\cite{okuta2017cupy} atop CUDA; a custom state-vector simulation is done for the data-embedded circuits. The software stack used in the experiment setup includes Python (NumPy/SciPy), scikit-learn~\cite{pedregosa2011jmlr}, imbalanced-learn (NearMiss, SMOTE)~\cite{lemaitre2017jmlr}, XGBoost~\cite{chen2016xgboost}, DEAP for NSGA-II evolutionary search~\cite{fortin2012deap} with Multiprocess for parallel evaluation~\cite{multiprocess}, and Optuna for hyperparameter optimization across all models~\cite{optuna}. This configuration enables efficient assembly of large pre-computed Gram matrices and accelerated validation/hyperparameter sweeps.

\subsection{Evaluation Protocol}
Given severe imbalance, we report precision, recall and F1. We also report training and inference runtimes for each model for the given data and underlying hardware~\cite{lemaitre2017jmlr,pedregosa2011jmlr}.

\section{Results}

\subsection{Aggregate Metrics}
Table~\ref{tab:metrics} reports test-set precision, recall, and F1 for all models at the default 0.50-threshold operating point; Fig.~\ref{fig:threshold_sweep} shows how each model’s F1 varies with threshold and indicates the peak-F1 threshold ($T'$).

\begin{table}[t]
\caption{Test-set precision, recall, and F1 across models at the default decision threshold 0.50.}
\label{tab:metrics}
\centering
\setlength{\arrayrulewidth}{0.8pt}
\setlength{\tabcolsep}{6pt}
\begin{tabular}{LCCC}
\hline
Model & Precision & Recall & F1 \\
\hline
QSVM + Genetic Search & 0.887 & 0.828 & 0.857 \\
SVM (linear)          & 0.888 & 0.841 & 0.863 \\
SVM (RBF)             & 0.888 & 0.841 & 0.863 \\
SVM (polynomial)      & 0.983 & 0.763 & 0.859 \\
Logistic Regression   & 0.670 & 0.828 & 0.741 \\
XGBoost               & 0.900 & 0.828 & 0.863 \\
\hline
\end{tabular}
\end{table}

Overall, linear and RBF SVMs achieve the highest F1 (0.864), closely followed by XGBoost (0.863), SVM (polynomial) (0.859), and QSVM + Genetic Search (0.857). Logistic regression trails with 0.741 F1. QSVM delivers a balanced precision–recall profile (0.887/0.828), comparable to XGBoost (0.900/0.828) and the linear/RBF SVMs (0.888/0.842), with a modest recall gap relative to the top SVMs. The polynomial SVM shows very high precision (0.983) but lower recall (0.763), indicating a more conservative decision boundary.

\subsection{Decision-Threshold Analysis}
\begin{figure}[t]
\centering
\includegraphics[width=\linewidth]{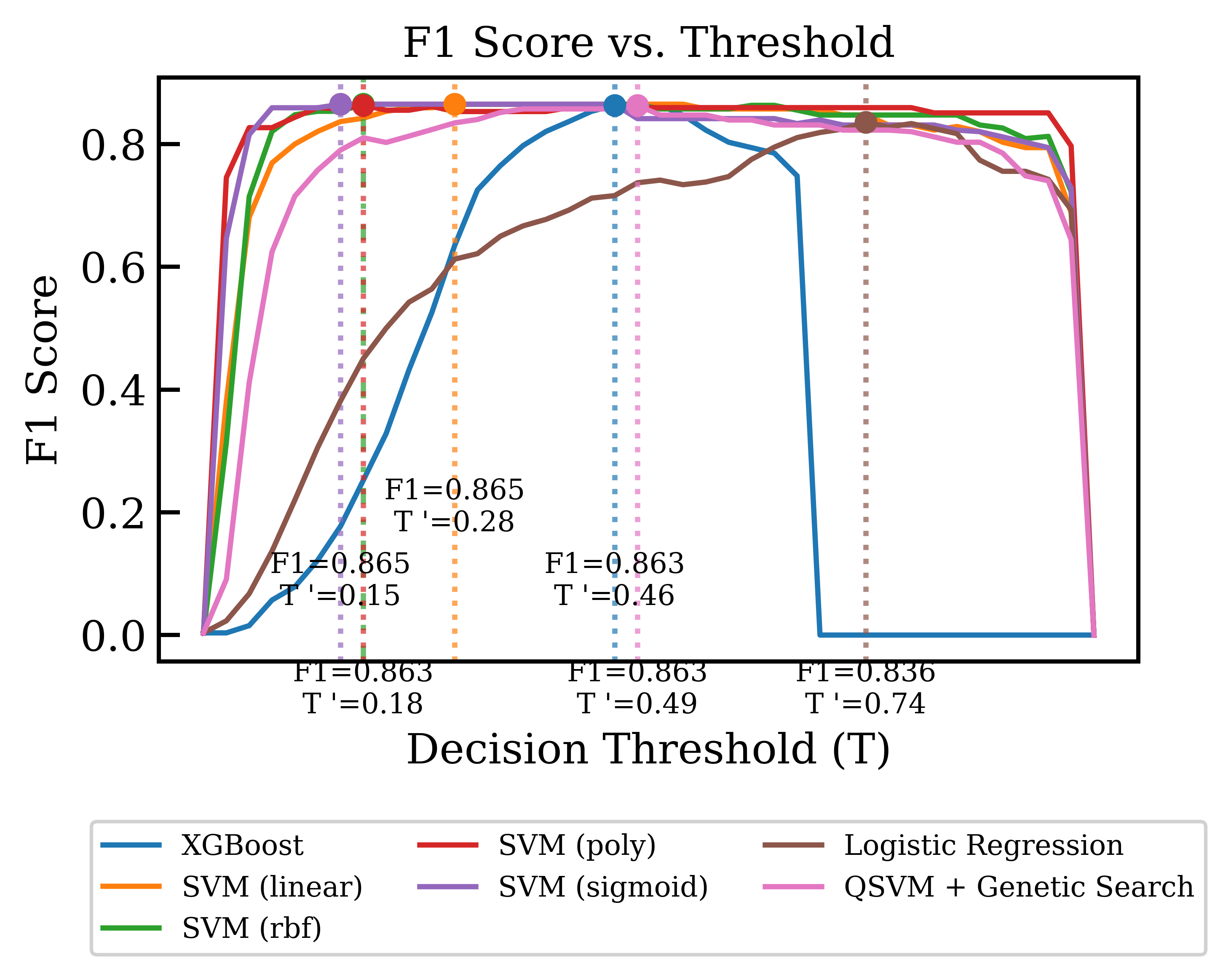}
\caption{F1 as a function of decision threshold $T$ for all models. Vertical dashed markers indicate peak-F1 thresholds ($T'$).}
\label{fig:threshold_sweep}
\end{figure}

We sweep the decision threshold for each model to trace precision, recall, and F1 as functions of threshold and identify the operating point that maximizes F1 (denoted $T'$). Fig.~\ref{fig:threshold_sweep} illustrates threshold sensitivity and marks $T'$ for each model. As the threshold decreases, recall increases at the cost of precision; higher thresholds improve precision but reduce recall. These curves show where each model reaches its best F1 and how sharply performance changes around that point. When desired, a chosen $T'$ can be fixed and applied consistently for test evaluation. In this case, even though the best thresholds are different for each model, the corresponding F1-score does not change much from the default threshold apart from Logistic Regression.

\subsection{Feature-Map Visualization}
\begin{figure}[t]
\centering
\includegraphics[width=\linewidth]{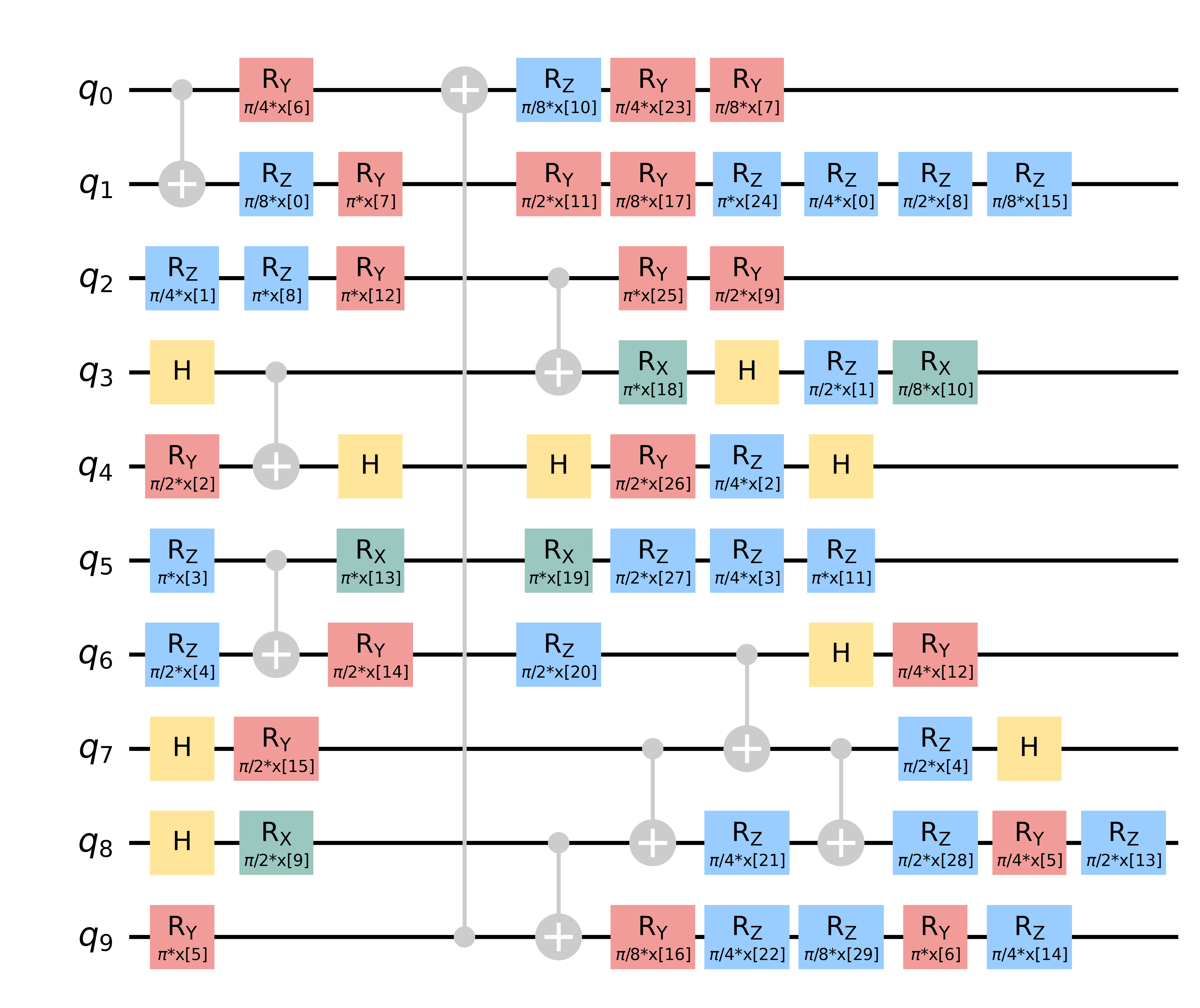}
\caption{Best quantum feature map identified by NSGA-II.}
\label{fig:qfm_best}
\end{figure}

Figure~\ref{fig:qfm_best} shows the top-performing quantum feature map identified by the NSGA-II search under a fixed qubit and circuit-depth budget; this circuit is used for the QSVM results reported above. It achieves a clear trade-off between expressivity and parsimony according to the gate-score objective ($g$), combining data-encoded single-qubit rotations with a sparse entangling topology consistent with the penalty-adjusted fitness ($M^{*},g^{*}$). However, we can find an obvious redundancy around qubit $q_4$ where two consecutive $H$ gates are applied effectively cancelling each other out. This type of redundancy may increase runtime if found in excess and can be mitigated manually or by letting the algorithm arrive there with more generations. The diagram was produced with Qiskit (\texttt{QuantumCircuit.draw("mpl")} for Matplotlib output~\cite{javadi2024quantum}). Identity gates are omitted because they do not affect the circuit’s unitary.

\subsection{Runtime Comparison}
We compare training and inference times across models; for QSVM, we additionally report the genetic-search cost. See Table~\ref{tab:runtime} for per-model wall-clock metrics. Our pipeline uses multiprocessing with two parallel workers; while larger training sets are feasible, scaling beyond this configuration would preclude multiprocessing and significantly increase runtime due to serial execution and heavier data throughput.

\begin{table}[t]
\caption{Runtime comparison across models.}
\label{tab:runtime}
\centering
\setlength{\arrayrulewidth}{0.8pt}
\setlength{\tabcolsep}{6pt}
\begin{tabular}{LCCC}
\hline
\multicolumn{1}{L}{Model} & \multicolumn{1}{C}{Genetic Search / gen} & \multicolumn{1}{C}{Train} & \multicolumn{1}{C}{Inference / sample} \\
                          & \multicolumn{1}{c}{(s)}                  & \multicolumn{1}{c}{(s)}   & \multicolumn{1}{c}{($\mu$s)}              \\
\hline
QSVM                & 150   & 3.0  & 57   \\
SVM (linear)        & ---   & 1.9  & 16.3 \\
SVM (RBF)           & ---   & 3.3  & 56   \\
SVM (poly)          & ---   & 2.9  & 30   \\
Logistic Reg        & ---   & 0.04 & 0.05 \\
XGBoost             & ---   & 0.30 & 0.06 \\
\hline
\end{tabular}
\end{table}

Genetic search introduces a one-time overhead of 41\,s for initial generation of parents ($\mu = 15$) and 150\,s per generation of offsprings ($\lambda = 70$); at this data scale, once the feature map is fixed, QSVM training (3.0\,s) and per-sample inference (57\,$\mu$s) were comparable to an RBF SVM (3.3\,s, 56\,$\mu$s), though slower than linear SVM and much slower than logistic regression and XGBoost in inference latency. Note that $\mu$ and especially $\lambda$ dominate the search runtime and are user-configurable.

\section{Summary \& Outlook}
Minority-class classification benefits from models and evaluation protocols that emphasize precision, recall, and F1. We presented a pipeline that combines compact feature-map search (NSGA-II) under fixed resource budgets with GPU-accelerated quantum simulation and Gram-matrix precomputation for efficiency.

Empirically, using QSVM as a base classifier in the pipeline, we achieved an F1 within about one hundredth of strong classical baselines at a common default decision threshold of 0.50. Threshold sweeps further showed where each model reaches its peak F1, with QSVM exhibiting a stable precision-recall trade-off over a broad range. The genetic search adds a one-time cost; at this data scale, once the feature map is found, QSVM training and inference were comparable to a classical kernel SVM. Due to the random nature of mutation and crossover steps involved, the Genetic search may require multiple runs to find the best featuremap. Depending on the number of evolutionary generations, the resulting circuit may achieve the best performance, but it is not necessarily optimal in terms of gate count or feature usage. It may help to let the algorithm run for more generations to tackle this.

Looking forward, several practical extensions are worth exploring. Hybrid ensembles such as stacking or voting and a pragmatic two-stage setup can improve scalability: run the classical model over the entire dataset (where it is fast and reliable), then pass only the ambiguous or error-prone subset to the quantum model. On real quantum hardware, end-to-end latency may be dominated by orchestration overheads (transpilation/compilation, queuing, communication) and repeated circuit executions to estimate kernel entries, while noise may reduce fidelity. Testing the pipeline on real hardware with noise mitigation is an important next step to quantify these effects and the resulting accuracy--cost trade-off. Broader evaluation on additional imbalanced datasets with different class ratios and feature characteristics can gauge generality of the method. We should assess whether the optimized feature map transfers to new data with similar patterns or benefits from light retuning. Finally, examining the reliability of the NSGA-II search across different distributions; its variability across runs, convergence behavior, and sensitivity to constraints; will clarify when the method consistently discovers compact, high-performing feature maps.

\bibliographystyle{IEEEtran}
\bibliography{IEEEabrv, references}

\end{document}